\documentclass[11pt]{article}
\usepackage[a4paper,margin=25mm]{geometry}
\usepackage{amsmath,amssymb}
\usepackage{newtxtext}
\usepackage{newtxmath}
\usepackage{graphicx}
\graphicspath{{figures/}}
\usepackage{subfig}
\usepackage{array}
\usepackage{placeins}
\usepackage{xcolor}
\usepackage[colorlinks=true,linkcolor=blue!50!black,citecolor=blue!50!black,urlcolor=blue!50!black]{hyperref}
\AtBeginDocument{\let\Gamma\varGamma\let\Delta\varDelta\let\Theta\varTheta\let\Lambda\varLambda
\let\Xi\varXi\let\Pi\varPi\let\Sigma\varSigma\let\Upsilon\varUpsilon\let\Phi\varPhi\let\Psi\varPsi\let\Omega\varOmega}

\def\be{\begin{equation}}
\def\ee{\end{equation}}

\def\ub{\mathbf{u}}

\def\bb{\mathbf{b}}

\def\thp{\theta^{\prime}}

\newcommand{\Rat}{\widetilde{Ra}}

\newcommand{\zhat}{\widehat{\mathbf{z}}}

\newcommand{\bvec}{\mathbf{b}}

\newcommand{\uvec}{\mathbf{u}}
\newcommand{\jvec}{\mathbf{j}}
\newcommand{\wvec}{\boldsymbol{\omega}}

\newcommand{\Nu}{\mathit{Nu}}
\newcommand{\Rey}{\mathit{Re}}

\title{The singular magnetostrophic limit of rotating magnetoconvection: asymptotic theory and simulations}
\author{Michael A. Calkins\textsuperscript{1,*},
Tobias G. Oliver\textsuperscript{1},
Ray Chesney\textsuperscript{1}
and Keith Julien\textsuperscript{2,\dag}\\[8pt]
\small\textsuperscript{1}Department of Physics, University of Colorado, Boulder, CO 80309, USA\\
\small\textsuperscript{2}Department of Applied Mathematics, University of Colorado, Boulder, CO 80309, USA\\
\small\textsuperscript{\dag}Deceased\\[6pt]
\small\textsuperscript{*}Corresponding author: \href{mailto:michael.calkins@colorado.edu}{michael.calkins@colorado.edu}\\[2pt]
\small ORCID: MAC \href{https://orcid.org/0000-0002-6917-5365}{0000-0002-6917-5365};
TGO \href{https://orcid.org/0009-0009-4018-8873}{0009-0009-4018-8873};
KJ \href{https://orcid.org/0000-0002-4409-7022}{0000-0002-4409-7022}}
\date{}

\begin{document}
\maketitle

\begin{abstract}
Planetary and stellar magnetic fields are generated by turbulent rotating convection. Many of these systems may be in magnetostrophic balance, in which the Coriolis, buoyancy and Lorentz forces are comparable, and inertia and viscosity are small. We study this regime in rotating magnetoconvection with an imposed vertical magnetic field. An asymptotically reduced model is derived and compared with direct numerical simulations (DNS) across Ekman numbers $Ek=10^{-4}$--$10^{-10}$. The reduced model must retain a vorticity equation for the geostrophically balanced depth-averaged flow that includes both viscosity and inertia, despite the asymptotically small Ekman number. DNS results converge to the reduced model as the Ekman number is reduced. The magnetostrophic limit is singular: viscosity is needed to determine the depth-averaged flow, even though its share of the energy budget vanishes as $Ek\to0$. As the Rayleigh number increases the kinetic energy becomes dominated by a two-dimensional (depth-invariant) flow at the scale of the domain. A scale-by-scale analysis shows how the magnetostrophic and geostrophic components of the flow transfer kinetic energy and temperature variance across scales.

\end{abstract}

\section{Introduction}

Planetary and stellar magnetic fields are generated by turbulent convection of an electrically conducting fluid~\cite{cJ11b,jmA15,kS25}, and rotation provides a robust mechanism for organizing this convection and generating large-scale magnetic field~\cite{kM19}. The force balance in natural dynamos remains debated. The two options most commonly cited are a magnetostrophic balance, in which buoyancy, Coriolis and Lorentz forces are comparable in magnitude while inertia and viscosity are small~\cite{jT63,pR88b}, and a geostrophic balance, in which the Lorentz force, while important, is a weaker, higher-order effect. Nor is it clear that a small force can be neglected: in singular perturbation problems, small effects can control the dynamics. Quasi-geostrophic theory, developed for large-scale ocean and atmosphere dynamics~\cite{hG68,jP87,gV06}, rotating convection~\cite{fB70,kJ98,aK25} and dynamos~\cite{mC15b,mC16,mC16b,mC17b,mP18,mC18}, is the classic example: the leading-order geostrophic balance is degenerate, so the evolution of a rapidly rotating system is determined by higher-order effects. Simulations of convection-driven dynamos find either geostrophic~\cite{rY16,nS17,jA17,mY22a,mY22b} or magnetostrophic~\cite{kS15,aS18,jN25} states, but the limited range of accessible parameters leaves either state possible for natural systems. This limitation motivates asymptotically reduced models, which build in the dominant force balance and so reduce the computational cost of modeling these systems. Such models have proved successful for rapidly rotating convection~\cite{kJ98a,mS06,kJ07} and for magnetoconvection in strong fields~\cite{kJ99c,kJ00}.
Here we study the finite-amplitude magnetostrophic state in a simplified magnetoconvective system in which a strong magnetic field is imposed parallel to the rotation axis, comparing an asymptotically reduced model with direct numerical simulations (DNS) of the full system. We derive a reduced model that reproduces the dynamics of the full system, and show that this requires retaining an evolution equation for the depth-invariant vorticity in which inertia and viscosity appear --- magnetostrophic convection is, in this sense, singular.

Rotating magnetoconvection (RMC) refers to the situation in which a buoyancy-driven, electrically conducting fluid is permeated by an externally imposed magnetic field and rotated about some axis. The Rayleigh--B\'enard geometry, consisting of a layer of fluid bounded by plane-parallel boundaries, is often used for investigating this problem given its simplified setup. The linear theory of RMC was first established by Chandrasekhar and Elbert~\cite{sC55,sC61}, extended to rapid rotation by Eltayeb~\cite{iE72,iE75}, and discussed in detail recently by Horn \& Aurnou~\cite{sH22}. The different linear regimes that are present in this system are conveniently characterized in terms of the non-dimensional Elsasser number, denoted by $\Lambda$, which is a measure of the ratio of Lorentz to Coriolis forces. The rotation and magnetically dominated states are characterized by $\Lambda \ll 1$ and $\Lambda \gg 1$, respectively, with the magnetostrophic state characterized by $\Lambda = O(1)$. When $\Lambda \ll 1$, convection onsets as spatially anisotropic flows that are aligned with the rotation axis -- often referred to as the geostrophic mode that characterizes the dominant force balance in this regime. However, as $\Lambda$ increases towards order unity the marginal curve changes shape, with the absolute minimum shifting to an order unity critical wavenumber, so that the convective cells have horizontal and vertical scales comparable to the depth of the layer, while the geostrophic mode represents a local minimum at high wavenumber.

Laboratory experiments with liquid metals have yielded insight into the finite-amplitude magnetostrophic regime of RMC. The mercury experiments of Nakagawa~\cite{yN57,yN59} appear to provide qualitative confirmation of the linear theory, where streak photography indicates that the observed convective scale changes from small to large as the Elsasser number increases from zero to order-unity values. Subsequent experiments in liquid gallium~\cite{jmA01} found that rotation and magnetic field jointly inhibit convection near onset, and that the flow is unsteady immediately beyond onset, with no well-defined steady regime. King and Aurnou~\cite{eK15} find that, as heuristically predicted~\cite{pR88b,pR13}, heat transport is increased relative to nonmagnetic convection in the $\Lambda = O(1)$ regime. 
Horn \& Aurnou~\cite{sH25} performed simulations of RMC for parameter values comparable to the Nakagawa experiments -- they only find evidence for the geostrophic branch characterized by small horizontal scales. The cause for this discrepancy is unclear, though some possibilities are differences in reported and actual parameter values or boundary condition differences.

In the present work we derive a new asymptotically reduced model for the magnetostrophic regime of RMC and validate it against DNS of the full governing equations. The model imposes the magnetostrophic balance pointwise at leading order, and the Ekman number is thereby eliminated from the equations --- removing the stiffness that makes simulation at the parameter values characterizing planetary and stellar interiors ($Ek \sim 10^{-15}$ in Earth's core) impossible. Previous magnetostrophic models have been developed for the dynamo problem in the form of axisymmetric, mean-field solutions in which the small-scale induction is prescribed rather than derived~\cite{pR14,cW15,kL18}; by contrast, the present model is derived asymptotically from the governing equations and retains fully nonlinear, three-dimensional convection. Whereas previous studies have compared fully nonlinear simulations against linear onset theory, we test the reduced model directly against the full nonlinear system. We find that output from the DNS converges to the reduced model output as the Ekman number is reduced. A key element of the reduction is the presence of a depth-invariant, geostrophic component of the flow in which the Coriolis force and the pressure gradient are balanced. In this sense, the present model retains many of the same features of the analysis of Taylor~\cite{jT63}. However, the magnetostrophic limit $Ek\rightarrow0$ is shown to be singular: the leading-order balance leaves the geostrophic flow undetermined, and the condition that determines it retains inertia and viscosity at every $Ek$. Tests that omit this geostrophic flow exhibit order-one differences with the DNS and complete reduced model. In section \ref{S:methods} we set up the non-dimensional governing equations and derive the asymptotic model. The results of the comparison are given in section \ref{S:results} and conclusions are provided in section \ref{S:conclusions}.

\section{Methods}
\label{S:methods}

In all cases we consider magnetoconvection in a rotating fluid layer of dimensional depth $H$. Only square horizontal cross-sections are used, the length of which is denoted by $L_h$. The system rotates about the vertical with rotation vector $\boldsymbol{\Omega} = \Omega \zhat$, the constant gravitational acceleration is given by $\mathbf{g} = - g \zhat$, and the imposed magnetic field is $\mathbf{B} = B_0 \zhat$. The fluid is Boussinesq with constant kinematic viscosity $\nu$, thermal diffusivity $\kappa$, magnetic diffusivity $\eta$, density $\rho$, coefficient of thermal expansion $\alpha$, and magnetic permeability $\mu_0$.

\subsection{Governing equations}
The non-dimensional equations governing rotating magnetoconvection in the quasi-static limit are given by \cite{mY19,jN22,mC23}
\be
\partial_t\uvec + \uvec\cdot\nabla\uvec  
  + \frac{1}{Ek} \zhat\times\uvec =  - \frac{1}{Ek} \nabla p
  + Q \partial_z\bvec + \frac{Ra}{Pr}\,T\zhat +
  \nabla^2\uvec, \label{eq:mom}
\ee
\be
D_t T = \frac{1}{Pr} \nabla^2 T
\label{eq:theta}
\ee
\be
0 = \partial_z\uvec + \nabla^2\bvec
\label{eq:ind}
\ee
\be
\nabla\cdot\uvec = 0,
\ee
\be
\nabla\cdot\bvec = 0 .
\ee
Here $\uvec$ is the velocity, $\bvec$ the induced magnetic field, $p$ the pressure, $T$ the temperature and $D_t\equiv\partial_t+\uvec\cdot\nabla$ the material derivative. The depth of the domain $H$ is used for length, $H^2/\nu$ for time, $\nu/H$ for velocity, $B_0\nu/\eta$ for the induced magnetic field, $2\Omega\rho\nu$ for pressure, and the temperature difference $\Delta T$ for temperature. 

The non-dimensional parameters appearing above are the Ekman, Chandrasekhar, Rayleigh and Prandtl numbers, defined by
\be
Ek = \frac{\nu}{2\Omega H^2}, \qquad
Q = \frac{B_0^2 H^2}{\rho \mu_0 \nu \eta}, \qquad
Ra = \frac{\alpha g \Delta T H^3}{\nu \kappa}, \qquad
Pr = \frac{\nu}{\kappa} .
\ee

Our goal is to maintain magnetostrophic balance in the DNS and we pick the non-dimensional parameters multiplying the Coriolis, Lorentz and buoyancy forces accordingly such that
\be
\frac{1}{Ek} \sim Q \sim \frac{Ra}{Pr} .
\ee
We assume the dependent variables are all order unity asymptotically; $\ub = O(1)$; $\bb = O(1)$; $T = O(1)$; $p = O(1)$, the factor $1/Ek$ multiplying the pressure gradient in \eqref{eq:mom} having already accounted for the geostrophic scaling of the pressure. These scalings are verified below. With these scalings we define the asymptotically reduced parameters as
\be
\Lambda \equiv Q\,Ek, \qquad \Rat \equiv Ra\,Ek.
\label{eq:reduced_params}
\ee
The first of these is the Elsasser number: with the Ekman number defined by the Coriolis
coefficient of \eqref{eq:mom}, $Ek=\nu/2\Omega H^{2}$, the combination
$Q\,Ek = B_0^{2}/2\Omega\rho\mu_0\eta$ is the conventional ratio of Lorentz to Coriolis
force, so we use $\Lambda$ for it throughout. All results reported below are at $\Lambda=1$ and $Pr=1$.

For the boundary conditions, we impose impenetrable, stress-free, isothermal and pseudo-vacuum (purely vertical field) conditions at the top and bottom boundaries. Writing $\uvec = \uvec_h + w\zhat$ and $\bvec = \bvec_h + b_z\zhat$ for the horizontal and vertical components of the velocity and induced magnetic field, these boundary conditions read
\be
w = \partial_z \uvec_h = 0, \qquad \bvec_h = 0, \qquad \text{at} \quad z = 0, 1,
\ee
\be
T = 1 \quad \text{at} \quad z = 0, \qquad T = 0 \quad \text{at} \quad z = 1 .
\ee
Together with $\nabla\cdot\bvec = 0$, the magnetic condition implies $\partial_z b_z = 0$ on the boundaries. All variables are taken to be periodic in the two horizontal directions. In this study we consider stress-free mechanical boundary conditions only -- the investigation of no-slip boundaries is deferred to future work.

\subsection{Asymptotically reduced model}
To derive the reduced model we first decompose every field into a horizontal mean and a fluctuation,
$T=\overline{T}(z,t)+\theta'$, $\uvec=\overline{\uvec}(z,t)+\uvec'$, and likewise
for $\bvec$ and $p$, with $\overline{(\cdot)}$ the average over the periodic directions.
Averaging the solenoidal constraints with impenetrable walls gives
$\overline{w}=\overline{b_z}=0$ implying that the mean flow and mean induced field are purely horizontal.
Consequently the mean self-advection vanishes identically, and quadratic terms survive
averaging only as vertical flux divergences. The horizontal means of \eqref{eq:mom}, \eqref{eq:theta} and \eqref{eq:ind} are then
\begin{align}
\partial_t\overline{\uvec}_h - \partial_z^2\overline{\uvec}_h
 + \frac{1}{Ek}\Big[\zhat\times\overline{\uvec}_h
 - \Lambda\,\partial_z\overline{\bvec}_h\Big]
 &= -\,\partial_z\overline{w'\uvec'_h} ,
\label{eq:mean-mom}\\
\partial_t\overline{T} - \frac{1}{Pr}\,\partial_z^{2}\overline{T}
 &= -\,\partial_z\overline{w'\theta'} ,
\label{eq:mean-heat} \\
\partial_z^2\overline{\bvec}_h + \partial_z\overline{\uvec}_h &= 0 .
\label{eq:mean-ind}
\end{align}

Subtracting the mean equations from the full system yields the fluctuation equations.
These are lengthy written out term by term, but every advective contribution has the
same three-part structure, so we collect them into the single operator
\be
\mathcal{A}\big[f'\big] \;\equiv\;
   \underbrace{\overline{\uvec}_h\!\cdot\!\nabla_\perp f'}_{\text{advection by the mean}}
 + \underbrace{w'\,\partial_z\overline{f}}_{\text{advection of the mean}}
 + \underbrace{\big(\uvec'\!\cdot\!\nabla f'\big)'}_{\text{eddy self-advection}} ,
\label{eq:advop}
\ee
where $(\cdot)'$ denotes removal of the horizontal mean, so that the outer prime on the
last term removes the horizontal mean of the self-advection, $\partial_z\overline{w'f'}$;
this is the flux divergence that appears on the right-hand sides of
\eqref{eq:mean-mom} and \eqref{eq:mean-heat}. With this notation the
fluctuation system is
\begin{align}
\partial_t\uvec' + \mathcal{A}\big[\uvec'\big]
  + \frac{1}{Ek}\,\zhat\times\uvec'
  &= - \frac{1}{Ek} \nabla p' + \frac{\Lambda}{Ek} \,\partial_z\bvec' + \frac{\Rat}{Ek Pr}\,\theta'\,\zhat + \nabla^2\uvec' ,
\label{eq:fluc-mom}\\
\partial_t \theta' + \mathcal{A}\big[\theta'\big] &= \frac{1}{Pr}\,\nabla^2 \theta' ,
\label{eq:fluc-heat}\\
\partial_z\uvec' + \nabla^2\bvec' &= 0 ,
\label{eq:fluc-ind}\\
\nabla\cdot\uvec' = 0 , \qquad \nabla\cdot\bvec' &= 0 .
\label{eq:fluc-div}
\end{align}
In \eqref{eq:advop} the mean field $\overline{f}$ is $\overline{\uvec}_h$ for the
momentum equation and $\overline{T}$ for the heat equation, so that $\mathcal{A}$
carries the mean shear $w'\partial_z\overline{\uvec}_h$ in the first case and the mean
temperature gradient $w'\partial_z\overline{T}$ in the second --- the latter being the
term that drives the convection. Note that \eqref{eq:fluc-ind} and \eqref{eq:fluc-div}
are unchanged in form from \eqref{eq:ind} since the induction equation is linear,
diagnostic and separates exactly into mean and fluctuating parts -- this is one of the reasons we use the quasi-static approximation here.

\subsection{Perturbation expansion and the reduced model}\label{S:perturbation}
Each field is represented as a perturbation expansion in the Ekman number, e.g.
\be
\uvec' = \uvec_0 + Ek\,\uvec_1 + \cdots ,\qquad
\overline{\uvec}_h = \overline{\uvec}_0 + Ek\,\overline{\uvec}_1 + \cdots ,
\label{eq:expansion}
\ee
and terms of equivalent order in $Ek$ are collected.

\paragraph{Mean balances.} At $\mathcal{O}(1)$, \eqref{eq:mean-mom} and \eqref{eq:mean-ind}
give the closed linear pair
$\zhat\times\overline{\uvec}_0=\Lambda\,\partial_z\overline{\bvec}_0$,
$\partial_z^2\overline{\bvec}_0=-\partial_z\overline{\uvec}_0$, whose only solution under
stress-free, pseudo-vacuum walls is $\overline{\uvec}_0=\overline{\bvec}_0=0$. The
$\mathcal{O}(Ek)$ terms of \eqref{eq:mean-mom} add the consistency check: their
depth average (the flux divergences integrating to boundary terms that vanish) gives
$\partial_t\overline{\uvec}_0=0$ --- a mean flow is not merely absent at leading order
but is not generated at the next. Of the mean equations only \eqref{eq:mean-heat} carries dynamics; at leading
order it reads
\be
\partial_t\overline{T}_0 + \partial_z\overline{w_0\theta_0}
 \;=\; \frac{1}{Pr}\,\partial_z^{2}\overline{T}_0 ,
\label{eq:mean-heat0}
\ee
which supplies the mean temperature gradient $\partial_z\overline{T}_0$
appearing in the fluctuating heat equation \eqref{eq:heat0} below.

\paragraph{Fluctuation balances.} Sorting the fluctuating momentum equation
(with the mean couplings now zero) gives
\begin{align}
&\underbrace{\zhat\times\uvec_0 + \nabla p_0 - \Lambda\,\partial_z\bvec_0
 - \frac{\Rat}{Pr}\,\theta_0\,\zhat}_{\mathcal{O}(1)}
 \nonumber\\
&\;+\; Ek\,\Big[\underbrace{\zhat\times\uvec_1 + \nabla p_1
 - \Lambda\,\partial_z\bvec_1 - \frac{\Rat}{Pr}\,\theta_1\,\zhat}_{\text{first-order balance}}
 \;+\; \underbrace{\partial_t\uvec_0
 + \big(\uvec_0\!\cdot\!\nabla\uvec_0\big)'
 - \nabla^2\uvec_0}_{\displaystyle \mathcal{R}[\uvec_0]}\Big]
 \;=\; \mathcal{O}(Ek^{2}) .
\label{eq:orders}
\end{align}
By design the leading order is the magnetostrophic balance,
\begin{equation}
\zhat\times\uvec_0 + \nabla p_0 - \Lambda\,\partial_z\bvec_0 - \frac{\Rat}{Pr}\theta_0\zhat = 0 .
\label{eq:magnetostrophic}
\end{equation}
The leading-order induction equation is simply
\be
\nabla^{2}\bvec_0 \;=\; -\,\partial_z\uvec_0 ,
\label{eq:ind0}
\ee
and the fluctuating heat equation is
\be
\partial_t\theta_0 + \big(\uvec_0\!\cdot\!\nabla\theta_0\big)'
 + w_0\,\partial_z\overline{T}_0
 \;=\; \frac{1}{Pr}\,\nabla^{2}\theta_0 .
\label{eq:heat0}
\ee
The solenoidal constraints are $\nabla\cdot\uvec_0 = 0$ and $\nabla\cdot\bvec_0 = 0$, where $w_0 = \zhat\cdot\uvec_0$. At first glance this system of equations is closed and therefore appears to be safe for numerical exploration. However, solvability is required to determine the flow completely, which we now show.

\paragraph{Depth-averaged geostrophic flow (solvability).} The perturbation problem is now set up completely. To ensure bounded solutions, solvability must be imposed. In physical terms, the correction problem is solvable only if the deferred forces ---
inertia, advection and viscosity --- exert no unbalanced torque on any depth-averaged flow;
the projection of $\mathcal{R}[\uvec_0]$ onto each null mode must vanish, and that
requirement is itself the missing evolution equation. The formal route for this procedure is outlined for a closely related problem in \cite{mC13}. Though Taylor \cite{jT63} does not employ perturbative techniques, his approach is closely related to that presented here. There is also a close connection between the model presented here and the planetary geostrophy model discussed in the context of oceanography and atmospheric science \cite{aR59,pW59,nP63,sD09,rK10b,iG11}.

To understand where solvability comes from we average
\eqref{eq:magnetostrophic} over the depth, where the operator is defined as
\be
\langle\cdot\rangle_z=\int_0^1(\cdot)\,dz .
\ee
Averaging the leading order balance then leads to 
\be
\zhat\times\langle\uvec_{h,0}\rangle_z + \nabla_\perp\langle p_0\rangle_z
 + \zhat\,\big[p_0\big]_0^1 - \Lambda\,\big[\bvec_0\big]_0^1
 - \frac{\Rat}{Pr}\,\langle\theta_0\rangle_z\,\zhat = 0 .
\label{eq:depthavg}
\ee
The horizontal component becomes
\be
\zhat\times\langle\uvec_{h,0}\rangle_z = -\nabla_\perp\langle p_0\rangle_z ,
\ee
because $\big[\bvec_{h,0}\big]_0^1$ vanishes at the pseudo-vacuum boundaries, where
$\bvec_{h,0}=0$. The depth-averaged flow is therefore geostrophic and we can define it in terms of a geostrophic streamfunction, $\uvec_\perp\equiv\langle\uvec_{h,0}\rangle_z=\nabla\times(\psi\zhat)$ so that $\psi\equiv-\langle p_0\rangle_z$. The leading order therefore
determines the convective flow from the temperature but leaves the depth-averaged flow
undetermined, and the equation for $\psi$ must come from depth-averaging the $\mathcal{O}(Ek)$ balance in \eqref{eq:orders}. An evolution equation for the depth-averaged flow is then obtained by the following condition
\be
\zhat\cdot\nabla_\perp\times\big\langle\mathcal{R}[\uvec_0]\big\rangle_z = 0 .
\label{eq:solvability}
\ee
After application we are left with
\be
\partial_t\zeta
+ \zhat\cdot\nabla_\perp\times\big\langle \big(\uvec_0\!\cdot\!\nabla\uvec_0\big)' \big\rangle_z 
= \nabla_\perp^2 \zeta
\ee
where the vorticity of the depth-averaged flow is given by $\zeta =\zhat\cdot\nabla_\perp\times\uvec_\perp$ with $\uvec_\perp \equiv \langle\uvec_{h,0}\rangle_z$ and stress-free conditions have been used to simplify the viscous term. This equation can be further simplified by defining the depth-varying component of the leading order flow as $\widetilde{\uvec}=\uvec_{0}-\uvec_\perp$, which contains all of $w_0$ so that $\langle\uvec_{h,0}\uvec_{h,0}\rangle_z=\uvec_\perp\uvec_\perp+\langle\widetilde{\uvec}_h\widetilde{\uvec}_h\rangle_z$ and we are left with
\be
\partial_t\zeta + \uvec_\perp\!\cdot\!\nabla_\perp\zeta
  = \nabla_\perp^2\zeta
  - \zhat\cdot\nabla_\perp\times\!\big(\nabla_\perp\!\cdot\!\langle\widetilde{\uvec}\widetilde{\uvec}\rangle_z\big).
\label{eq:barotropic_vort}
\ee
The depth-averaged geostrophic component of the flow evolves according to a vorticity equation with a Reynolds-stress forcing of the depth-varying flow on the right hand side. The reduced system is now completely specified. 

To summarize, the reduced magnetostrophic model is given by
\be
\zhat\times\uvec_0 + \nabla p_0 - \Lambda\,\partial_z\bvec_0 - \frac{\Rat}{Pr}\theta_0\zhat = 0 ,
\ee
\be
\nabla^{2}\bvec_0 \;=\; -\,\partial_z\uvec_0 ,
\ee
\be
\partial_t\theta_0 + \big(\uvec_0\!\cdot\!\nabla\theta_0\big)'
 + w_0\,\partial_z\overline{T}_0
 \;=\; \frac{1}{Pr}\,\nabla^{2}\theta_0 ,
\ee
\be
\partial_t\overline{T}_0 + \partial_z\overline{w_0\theta_0}
 \;=\; \frac{1}{Pr}\,\partial_z^{2}\overline{T}_0 ,
\ee
\be
\nabla \cdot \uvec_0 = 0 ,
\ee
\be
\nabla \cdot \bvec_0= 0 ,
\ee
\be
\partial_t\zeta + \uvec_\perp\!\cdot\!\nabla_\perp\zeta
  = \nabla_\perp^2\zeta
  - \zhat\cdot\nabla_\perp\times\!\big(\nabla_\perp\!\cdot\!\langle\widetilde{\uvec}\widetilde{\uvec}\rangle_z\big).
\ee
with $w_0=\theta_0=0$, $\bvec_{h,0}=0$, $\overline{T}_0=1$ at $z=0$ and $\overline{T}_0=0$ at $z=1$; since $\uvec_0$ is inviscid only the impenetrability condition is imposed on it, and $\zeta$ is depth-invariant.

Note that the Ekman number is absent from the above equations --- the stiffness of the original system has been alleviated through the reduction procedure. The depth-averaged geostrophic flow couples to the magnetostrophic flow through the advection term in the heat equation; below we characterize this coupling in the simulations. Inertia and viscosity are present in this component of the flow --- neither can be neglected relative to the other; they represent the leading-order physics of
this one mode at every $Ek$, which is the precise sense in which the
magnetostrophic limit is singular. 

\paragraph{Connection to Taylor's constraint.} We note that applying the same solvability operation to the leading-order balance \eqref{eq:magnetostrophic} yields the plane-layer equivalent of Taylor's constraint, i.e. 
\be
\zhat\cdot\nabla_\perp\times\langle\Lambda\,\partial_z\bvec_{h,0}\rangle_z=0,
\ee
which essentially states that no depth-averaged axial torque can exist on a geostrophic contour. 
In the present system Taylor's constraint is satisfied identically, because the depth-invariant mode
induces no field and the Lorentz term depth-averages to a wall term that the pseudo-vacuum
condition removes, so it places no restriction on $\psi$. The geostrophic flow is instead set
by inertia and viscosity at the next order, and since the diagnostic field supplies no restoring
torque the result is the depth-averaged vorticity equation \eqref{eq:barotropic_vort} rather than
torsional waves  \cite{sB70}. 

\subsection{Linear theory of rotating magnetoconvection}\label{S:linear}

A brief overview of the linear theory for rotating magnetoconvection is presented here to help set the stage for nonlinear results. Because of the simplified form of the reduced model, its linear theory is straightforward to develop and is equivalent to the asymptotic limits of the stability problem discussed in Refs.~\cite{sC55,sC61}. Writing the vertical velocity and temperature with the gravest vertical structure the boundary conditions permit, $\propto\sin(\pi z)\,e^{i\mathbf{k}_\perp\cdot\mathbf{x}_\perp+\sigma t}$ (the horizontal velocity, pressure and $b_z$ then vary as $\cos(\pi z)$),
and eliminating the velocity and induced field in favor of $\theta$ gives the growth rate
\be
\sigma(k) = \frac{1}{Pr}\left[\frac{\Lambda\,k^2\,\Rat}{k^2+(1+\Lambda^2)\pi^2} - (k^2+\pi^2)\right] .
\label{eq:sigma_reduced}
\ee
Setting $\sigma=0$ recovers the marginal curve given by
\be
\Rat_m(k) = \frac{ (\pi^2+k^2)[k^2+\pi^2(1+\Lambda^2)] }{ \Lambda k^2 } .
\label{eq:marginal}
\ee
Seeking the minimum value we find the critical wavenumber $k_c = \pi(1+\Lambda^2)^{1/4}$ and critical Rayleigh number
\be
\Rat_c = \frac{\pi^{2}\big(1+\sqrt{1+\Lambda^{2}}\big)^{2}}{\Lambda} .
\label{eq:Ratc}
\ee
The critical Rayleigh number \eqref{eq:Ratc} is non-monotonic in $\Lambda$, with a minimum $\Rat_c=3\sqrt{3}\,\pi^{2}=51.28$ at $\Lambda=\sqrt{3}$, corresponding to $k_c \approx 4.44$. For simplicity we use $\Lambda=1$ throughout this work and this value leads to $\Rat_c \approx 57.52$ and $k_c \approx 3.74$. The critical wavelength is then $\lambda_c  = 2\pi/k_c \approx 1.7$, so that a single convection roll (half of a cell) is comparable in size to the layer depth -- magnetostrophic convection has an $\mathcal{O}(1)$ aspect ratio.

The marginal curve of steady convection of the full (non-reduced) system is given by \cite{sC61}
\be
\Rat_m^{(\rm NS)}(k) = \frac{1}{k^{2}}\left[K^{2}\big(Ek\,K^{4}+\Lambda\pi^{2}\big)
 + \frac{\pi^{2}K^{4}}{Ek\,K^{4}+\Lambda\pi^{2}}\right], \qquad K^{2}=\pi^{2}+k^{2} ,
\label{eq:marginal_full}
\ee
where we use the notation $(NS)$ (`Navier-Stokes') to distinguish it from the reduced model. At fixed wavenumber $k$, the limit $Ek\rightarrow0$ of \eqref{eq:marginal_full} recovers \eqref{eq:marginal}. For $k\sim Ek^{-1/3}$, however, $Ek\,K^{4}$ dominates $\Lambda\pi^{2}$ so that the influence of the imposed magnetic field drops out and \eqref{eq:marginal_full} becomes the marginal curve of rotating, quasi-geostrophic (QG) convection -- its minimum lies at $\Rat_{c}^{(\rm QG)} \simeq8.70\,Ek^{-1/3}$.

\begin{figure}[t]
\centering
\includegraphics[width=0.62\textwidth]{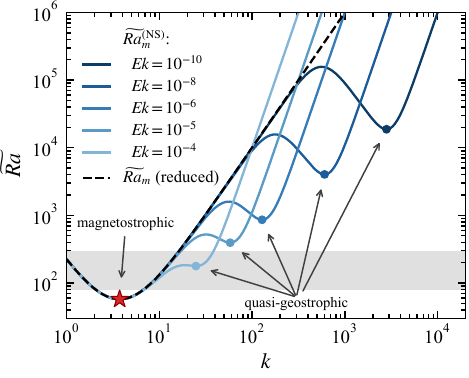}
\caption{The marginal curve for rotating magnetoconvection at $\Lambda=1$.
Marginal stability curves for the reduced model $\Rat_m(k)$ and the full equations $\Rat_m^{(\rm NS)}(k)$ (color, darkest for the smallest $Ek$) are shown; the dashed curve is the reduced model. The grey band marks the range of $\Rat$ simulated, $80\le\Rat\le300$. The star marks the magnetostrophic minimum, shared by every curve, and circles mark the
quasi-geostrophic minimum of each full curve.}
\label{fig:linear}
\end{figure}

The marginal curves corresponding to both the reduced model and the complete equations are shown in figure~\ref{fig:linear} for $\Lambda = 1$. The full curves have two distinct minima. The reduced model is shown by the black dashed curve and coincides with the low-wavenumber part of every full curve -- its minimum is marked by the red star. The NS marginal curve is shown for five values of the Ekman number where we observe both the magnetostrophic mode at low wavenumber and the local minima corresponding to the QG mode that pushes toward higher wavenumber and critical Rayleigh number as the Ekman number is reduced.  The behavior of these curves is consistent with the inviscid nature of the magnetostrophic mode and the viscous nature of the QG mode.
The grey band in figure~\ref{fig:linear} marks the range $80\le\Rat\le300$ of the nonlinear simulations reported in \S\ref{S:results}. The quasi-geostrophic minimum falls inside this range only at $Ek=10^{-4}$, where it lies at $\Rat=178$, $k\approx25$; at $Ek=10^{-5}$ it lies just above it, at $\Rat=394$, $k\approx58$, and at $Ek\le10^{-6}$ it lies above $\Rat=860$.

\subsection{Numerical methods}\label{S:numerics}
All models are solved numerically with the QuICC code \cite{pM16} (\url{https://github.com/QuICC/}) in which Chebyshev polynomials are used in the vertical and Fourier series in the periodic horizontal directions. Time-stepping is performed with a third-order implicit--explicit Runge--Kutta scheme of Spalart et al.~\cite{pS91} -- all linear terms are treated implicitly and nonlinear terms are treated explicitly.

Both the reduced model and the DNS represent the velocity through
toroidal and poloidal potentials
so that $\nabla\cdot\uvec=0$ is
satisfied identically; the horizontally uniform flow, which the potentials do not represent,
is computed separately from \eqref{eq:mean-mom} and \eqref{eq:mean-ind}. The induced field
is not evolved in either code: in the reduced model it is computed diagnostically from the velocity by
\eqref{eq:ind}, which preserves $\nabla\cdot\bvec=0$. In the DNS the quasi-static induction equation is solved in the equivalent
electric-potential form rather than for the induced field directly. Denoting the electric potential as $\phi$, Ohm's law is $\jvec=-\nabla\phi+\uvec\times\zhat$. Charge conservation, $\nabla\cdot\jvec=0$, then requires
\be
\nabla^{2}\phi = \zhat\cdot\nabla\times\uvec ,
\label{eq:potential}
\ee
so that a single Poisson equation sourced by the vertical vorticity replaces the
evolution of $\bvec$, and the Lorentz force becomes $\jvec\times\zhat$.
The associated boundary condition is $\partial_z\phi = 0$ at $z = 0,1$: since
$\uvec\times\zhat$ is horizontal, this is the statement that no current crosses
the boundaries, $\zhat\cdot\jvec = 0$, as implied by the pseudo-vacuum condition.

Small Ekman numbers are reachable in the DNS for two different reasons. First, the Coriolis and Lorentz terms are treated implicitly, thus relaxing any restriction associated with their stiffness. Second, the viscous diffusion time is the natural time scale in the magnetostrophic regime: in these units the flow speed at a given $\Rat$ is nearly independent of $Ek$, so the time step need not decrease as $Ek$ is reduced. This behavior is similar to that found in non-magnetic rotating convection whereby the choice of non-dimensionalization can have a dramatic influence on the conditioning of the numerical system \cite{kJ25,aK25}.

Two horizontal domain widths were used, $L_h=3\lambda_c$ and $6\lambda_c$. The DNS cases were
run in both boxes at every Ekman number for $\Rat\le150$, fifteen $(Ek,\Rat)$ pairs, and in
the $3\lambda_c$ box alone above that. 
Across the fifteen
pairs $\Nu$ differs between the two boxes by at most $1.1\%$ (median $0.13\%$), $Re_z$ by at most $2.7\%$ and $D_\nu$ by at most
$4.9\%$. The total Reynolds number is not box-independent: it
differs between the two boxes by up to a factor of about two for $Ek\le10^{-5}$ ($2.5$ at $Ek=10^{-4}$). The
disagreement is absent at $\Rat\le100$ and appears at $\Rat=150$, where the depth-invariant
mode emerges, so it is the condensate---and not the convection that feeds it---whose
amplitude is limited by the domain. Any depth-averaged energy quoted below must therefore be
read as domain-dependent.

Spatial resolution was checked a posteriori on saturated states. We required the
one-dimensional spectra of each field, taken separately in each horizontal direction and in
the vertical, to fall by at least three decades from their maximum to the truncation, and
refined the grid where they did not. In the reduced model the most demanding field is the
depth-averaged vorticity, whose enstrophy reaches the dissipation wavenumber $k_\nu$ of
\eqref{eq:kraichnan_scale}; the largest resolved wavenumber, $k_{\max}=N_hk_0$ with
$k_0=k_c/3$ the box-scale wavenumber, exceeds the time-median $k_\nu$ by a factor between $4.7$
and $7.1$ at every $\Rat$ (\S\ref{S:lengths}). The vertical structure is simple and needs few
Chebyshev modes: in the reduced model at $\Rat=200$ and $300$ ($N_z=23$) the Chebyshev
spectra of every field fall by more than six decades from their maximum to the truncation.
The small vertical resolution also limits the parallel efficiency of the computations: there is
too little work per processor to make efficient use of large numbers of processors, which is one
reason it is time consuming to extend these simulations beyond the Rayleigh numbers considered here.

Initial states were either a random temperature perturbation or a saturated state at lower
Rayleigh number.

Table~\ref{tab:numerics} lists the final spectral resolution, mean timestep and time-averaged output of each $3\lambda_c$-box simulation shown in the figures. The per-run record is part of the data archive described under Data accessibility. 

\begin{table}[tp]
\caption{Numerical parameters and time-averaged output of the simulations shown in the
figures. $N_h$ is the largest horizontal Fourier mode index, $N_z$ the highest Chebyshev
degree and $\langle\Delta t\rangle$ the mean timestep over the averaging window;
$^{\dagger}$part of the window was computed on a coarser grid.
$Re_h=(Re^{2}-Re_z^{2})^{1/2}$.}
\label{tab:numerics}
\footnotesize
\renewcommand{\arraystretch}{1.12}
\centering
\setlength{\tabcolsep}{4pt}
\begin{tabular}{lrrrcccc}
\hline
\rule{0pt}{2.9ex}$Ek$ & $\Rat$ & $N_h$ & $N_z$ & $\langle\Delta t\rangle$ & $\Nu$ & $Re_z$ & $Re_h$ \\
\hline
\noalign{\vskip 4pt}
\multicolumn{8}{c}{\emph{DNS, $3\lambda_c$ box}} \\
\noalign{\vskip 3pt}
$10^{-4}$ & 80 & 96 & 32 & $1.0\times10^{-4}$ & 1.154 & 2.73 & 7.99 \\
 & 100 & 96 & 32 & $4.0\times10^{-5}$ & 1.236 & 4.14 & 14.9 \\
 & 150 & 96 & 32 & $8.0\times10^{-6}$ & 1.406 & 9.78 & 66.6 \\
 & 200 & 128 & 32 & $3.0\times10^{-6}$ & 1.789 & 19.5 & 182 \\
 & 300 & 192 & 32 & $2.0\times10^{-6}$ & 3.123 & 49.0 & 97.9 \\
\noalign{\vskip 2pt}
$10^{-5}$ & 80 & 96 & 32 & $1.0\times10^{-4}$ & 1.154 & 2.67 & 8.02 \\
 & 100 & 96 & 32 & $4.0\times10^{-5}$ & 1.232 & 3.82 & 14.5 \\
 & 150 & 96 & 32 & $8.0\times10^{-6}$ & 1.334 & 6.09 & 50.5 \\
 & 200 & 128 & 32 & $7.0\times10^{-6}$ & 1.466 & 9.06 & 211 \\
 & 300 & 192 & 32 & $2.0\times10^{-6}$ & 1.915 & 20.4 & 679 \\
\noalign{\vskip 2pt}
$10^{-6}$ & 80 & 96 & 32 & $1.0\times10^{-4}$ & 1.154 & 2.66 & 8.02 \\
 & 100 & 96 & 32 & $4.0\times10^{-5}$ & 1.228 & 3.77 & 14.4 \\
 & 150 & 96 & 32 & $8.0\times10^{-6}$ & 1.324 & 5.82 & 55.3 \\
\noalign{\vskip 2pt}
$10^{-8}$ & 80 & 96 & 32 & $1.0\times10^{-4}$ & 1.152 & 2.65 & 7.92 \\
 & 100 & 96 & 32 & $4.0\times10^{-5}$ & 1.234 & 3.81 & 14.6 \\
 & 150 & 96 & 32 & $8.0\times10^{-6}$ & 1.325 & 5.81 & 55.4 \\
 & 200 & 128 & 32 & $3.0\times10^{-6}$ & 1.432 & 7.80 & 200 \\
\noalign{\vskip 2pt}
$10^{-10}$ & 80 & 96 & 32 & $1.0\times10^{-4}$ & 1.153 & 2.66 & 7.93 \\
 & 100 & 96 & 32 & $4.0\times10^{-5}$ & 1.230 & 3.79 & 14.6 \\
 & 150 & 96 & 32 & $8.0\times10^{-6}$ & 1.332 & 5.86 & 82.5 \\
 & 200 & 192$^{\dagger}$ & 32 & $6.9\times10^{-6}$ & 1.439 & 7.84 & 205 \\
 & 300 & 288 & 32 & $2.0\times10^{-6}$ & 1.482 & 10.3 & 504 \\
\noalign{\vskip 4pt}
\multicolumn{8}{c}{\emph{Reduced model, $3\lambda_c$ box}} \\
\noalign{\vskip 3pt}
 & 80 & 31 & 31 & $2.0\times10^{-4}$ & 1.153 & 2.66 & 8.12 \\
 & 100 & 31 & 31 & $2.0\times10^{-4}$ & 1.228 & 3.78 & 14.5 \\
 & 150 & 63 & 31 & $4.9\times10^{-5}$ & 1.336 & 5.88 & 81.7 \\
 & 200 & 95 & 23 & $1.4\times10^{-5}$ & 1.409 & 7.62 & 193 \\
 & 300 & 255 & 23 & $1.8\times10^{-6}$ & 1.494 & 10.3 & 509 \\
\hline
\end{tabular}
\end{table}

\subsection{Diagnostics}

Here we define the output measures reported in the results section. The heat transport is
measured by the Nusselt number and the flow speed by a Reynolds number based on the rms
velocity,
\begin{equation}
\Nu = 1 + Pr\,\langle w\theta\rangle_V ,
\qquad
\Rey = \langle \uvec\cdot\uvec\rangle_V^{1/2} .
\label{eq:diagnostics}
\end{equation}
We also use the vertical Reynolds number $Re_z=\langle w^{2}\rangle_V^{1/2}$, which excludes
the horizontal flow, and with it the depth-averaged flow.
All three are time-averaged over the statistically steady window.

The viscous and Ohmic dissipation rates per unit volume are given by
\begin{equation}
D_\nu = \langle|\wvec|^2\rangle_V ,
\qquad
D_\eta = \Lambda\,\langle|\jvec|^2\rangle_V ,
\label{eq:dissipation}
\end{equation}
where $\langle\cdot\rangle_V$ denotes a volume average and the vorticity and current density are 
\begin{equation}
\wvec = \nabla\times\uvec , \qquad \jvec = \nabla\times\bvec .
\end{equation}
In a statistically steady state of the DNS these dissipation rates balance the buoyancy production according to
\begin{equation}
Ek\,D_\nu + D_\eta
  = \frac{\Rat}{Pr^{2}}\,(\Nu-1) .
\label{eq:budget}
\end{equation}
The total dissipation is therefore fixed by $\Nu$; it is the \emph{partition} between
viscous and Ohmic dissipation that carries independent information, and we report
it as the Ohmic fraction $f_\Omega = D_\eta/(Ek\,D_\nu+D_\eta)$.

The corresponding identity for the reduced model is
\begin{equation}
D_\eta = \frac{\Rat}{Pr^{2}}\,(\Nu-1) ,
\label{eq:budget_red}
\end{equation}
which is the limit $Ek\to0$ of \eqref{eq:budget}. The reduced model therefore has
$f_\Omega=1$ identically and viscous dissipation does not directly influence heat transport. For the reduced model we compute $D_\nu$ from the total vorticity vector rather than just the depth-averaged component.

It is now well known that rapidly rotating convection can transfer kinetic energy upscale into a large-scale,
depth-independent flow~\cite{kJ12,aR14,cG14,bF14,sM21,jN26}. To characterize this transfer in the present system, we split the fluctuating velocity into its depth-averaged part $\uvec_\perp=\langle\uvec'_h\rangle_z$
and the depth-varying remainder $\widetilde{\uvec}=\uvec'-\uvec_\perp$, which contains all of
$w'$, and depth-average the
horizontal momentum equation~\eqref{eq:mom}; with the stress-free and pseudo-vacuum
conditions the vertical-derivative viscous and Lorentz terms vanish, giving
\be
\partial_t\uvec_\perp + \uvec_\perp\!\cdot\!\nabla_\perp\uvec_\perp
  + \nabla_\perp\!\cdot\!\langle\widetilde{\uvec}\widetilde{\uvec}\rangle_z
  = \nabla_\perp^2\uvec_\perp
  - \frac{1}{Ek}\Big(\zhat\times\uvec_\perp + \nabla_\perp\langle p\rangle_z\Big).
\label{eq:barotropic_mom}
\ee
Continuity and impermeable walls make the depth-averaged flow horizontally non-divergent,
and taking the curl of \eqref{eq:barotropic_mom} eliminates the pressure gradient and the
Coriolis term, recovering exactly the solvability equation~\eqref{eq:barotropic_vort} of
\S\ref{S:perturbation}: the depth-averaged DNS dynamics and the closure of the reduced model are the same
equation, arrived at from opposite directions.

The corresponding depth-averaged kinetic energy is
\be
\mathcal{E} = \tfrac{1}{2}\big\langle |\uvec_\perp|^2 \big\rangle_A ,
\label{eq:barotropic_energy}
\ee
where $\langle\,\cdot\,\rangle_A$ is a horizontal average. Dotting \eqref{eq:barotropic_mom}
with $\uvec_\perp$ and horizontally averaging, the Coriolis, pressure, and self-advection
terms vanish, leaving
\be
\frac{d\mathcal{E}}{dt}
  = \underbrace{\big\langle \langle\widetilde{\uvec}\widetilde{\uvec}\rangle_z : \nabla_\perp\uvec_\perp \big\rangle_A}_{\text{production by depth-varying eddies}}
  - \underbrace{\big\langle |\nabla_\perp\uvec_\perp|^2 \big\rangle_A}_{\text{viscous dissipation}} .
\label{eq:barotropic_budget}
\ee
The production term measures the upscale transfer of energy from the convective
eddies into the depth-invariant mode; a positive production balanced by viscous dissipation
maintains the box-scale flow in a statistically steady state.

The distribution of kinetic energy across horizontal scales is described by the spectra of
the two parts of the flow. Writing $\hat{f}(\mathbf{k},z)$ for the horizontal Fourier
coefficient of $f$ at wavevector $\mathbf{k}$, we define
\be
\mathcal{E}(k_h) = \tfrac12\sum_{|\mathbf{k}|=k_h}\big|\hat{\uvec}_\perp(\mathbf{k})\big|^{2} ,
\qquad
\widetilde{\mathcal{E}}(k_h) = \tfrac12\sum_{|\mathbf{k}|=k_h}
  \big\langle\big|\hat{\widetilde{\uvec}}(\mathbf{k},z)\big|^{2}\big\rangle_z ,
\label{eq:ke_spectra}
\ee
where the sum runs over wavevectors in the shell of width $k_0=2\pi/L_h$ about $k_h$. The
spectrum of the vertical velocity is defined in the same way,
$E_w(k_h)=\tfrac12\sum_{|\mathbf{k}|=k_h}\langle|\hat{w}(\mathbf{k},z)|^{2}\rangle_z$.

We carry out a scale-by-scale analysis of the transport of kinetic and thermal energy, with
the advecting velocity split into $\uvec_\perp$ and $\widetilde{\uvec}$. The transfer of kinetic energy into horizontal wavenumber $k_h$ by the
flow $\mathbf{v}$ ($\mathbf{v}=\uvec_\perp$ or $\widetilde{\uvec}$), and the corresponding flux
from scales larger than $2\pi/k_h$ to smaller scales, are
\be
\mathcal{T}_u[\mathbf{v}](k_h) = -\sum_{|\mathbf{k}|=k_h}
  \Big\langle \mathrm{Re}\Big[\hat{\uvec}'^{*}(\mathbf{k},z)\cdot
  \widehat{\big(\mathbf{v}\!\cdot\!\nabla\uvec'\big)}(\mathbf{k},z)\Big]\Big\rangle_z ,
\qquad
\Pi_u[\mathbf{v}](k_h) = -\sum_{k_h'\le k_h}\mathcal{T}_u[\mathbf{v}](k_h') ,
\label{eq:ke_flux}
\ee
with the same shell sum as in~\eqref{eq:ke_spectra}. Both $\uvec_\perp$ and $\widetilde{\uvec}$ move energy between scales, and $\Pi_u[\mathbf{v}]>0$ indicates transfer towards smaller scales. In the reduced model the depth-varying flow carries no inertia, so
$\Pi_u[\mathbf{v}]$ there measures the transfer the advecting flow would effect.

The thermal energy transport is defined in the same way from the temperature variance,
\be
\mathcal{T}_\theta[\mathbf{v}](k_h) = -\sum_{|\mathbf{k}|=k_h}
  \Big\langle \mathrm{Re}\Big[\hat{\theta}'^{*}(\mathbf{k},z)\,
  \widehat{\big(\mathbf{v}\!\cdot\!\nabla\thp\big)}(\mathbf{k},z)\Big]\Big\rangle_z ,
\qquad
\Pi_\theta[\mathbf{v}](k_h) = -\sum_{k_h'\le k_h}\mathcal{T}_\theta[\mathbf{v}](k_h') .
\label{eq:theta_flux}
\ee
The depth-averaged flow advects $\thp$ only
horizontally; $\widetilde{\uvec}$ also carries the vertical advection $w'\partial_z\thp$.

\section{Results}
\label{S:results}

\subsection{Flow structure}\label{S:regimes}
\begin{figure}[t]
\centering
\includegraphics[width=\textwidth]{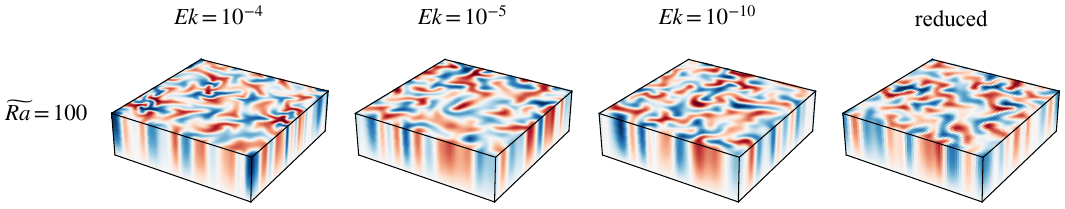}\\[2pt]
\includegraphics[width=\textwidth]{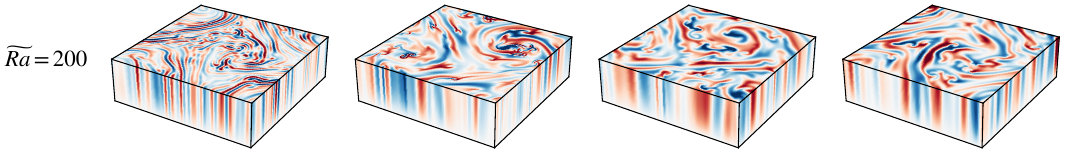}\\[2pt]
\includegraphics[width=\textwidth]{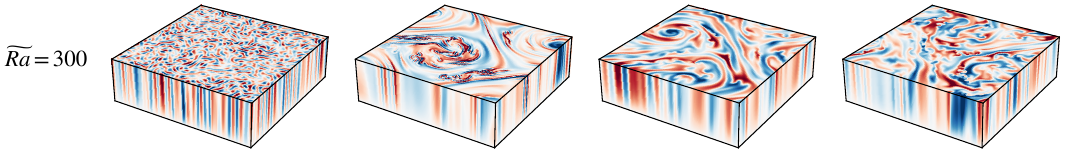}
\caption{Visualizations of the vertical velocity $w$ at $\Rat=100$ (top row), $200$ (middle row) and
$300$ (bottom row). Columns, left to right:
DNS at $Ek=10^{-4}$, $10^{-5}$ and $10^{-10}$, and the reduced model. Each panel
is a cutaway of the lower half of the box and the vertical is stretched by a factor of three;
the color scale of each panel spans $\pm2.5$ standard deviations of $w$ on its mid-plane.}
\label{fig:r300_3d}
\end{figure}

Visualizations for a range of cases across Ekman number and $\Rat$ are shown in figure~\ref{fig:r300_3d}. The vertical coordinate has been stretched to better show the flow structure. Flows quickly become disordered with increasing $\Rat$ and horizontal motions dominate right above the onset. By $\Rat=150$ there is a large-scale depth-invariant vortex that shears the convective structure. For $Ek=10^{-4}$ we find that the flow transitions to small-scale QG convection at sufficiently large $\Rat$. For $Ek=10^{-5}$ we do not observe this transition, likely because of the limited range of $\Rat$ explored here -- the critical Rayleigh number for QG convection is $\Rat_c^{(\rm QG)}=394$ for this Ekman number (\S\ref{S:linear}) -- though small-scale structure becomes evident for this case indicating that it may be headed toward that transition. The flows observed for $Ek=10^{-10}$ are essentially equivalent to those in the reduced model.

\begin{figure}[t]
\centering
\subfloat[]{\includegraphics[width=0.46\textwidth]{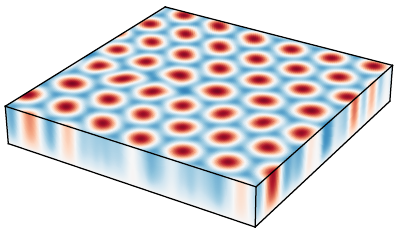}\label{fig:contrast_off}}
\hfill
\subfloat[]{\includegraphics[width=0.46\textwidth]{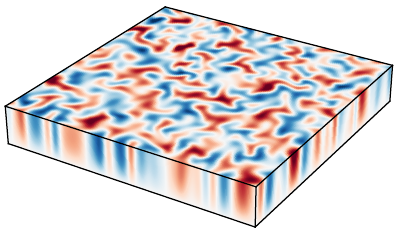}\label{fig:contrast_on}}
\caption{Reduced model simulations at
$\Rat=100$: (a) without the geostrophic flow ($\Nu=1.94$, steady) and (b) with the geostrophic flow ($\Nu=1.23$). Fluctuating temperature $\thp$ is shown in the large ($6\lambda_c$) box. Each panel is a cutaway of the lower half of the box with the vertical stretched by a factor of three.}
\label{fig:contrast}
\end{figure}

The role of the geostrophic depth-invariant flow was tested by setting its amplitude to zero, in a reduced-model simulation in the $6\lambda_c$ box. Figure~\ref{fig:contrast} shows visualizations of the fluctuating temperature for $\Rat=100$ both (a) without and (b) with the geostrophic flow. Order one changes in the flow regime are seen -- whereas without it the flow shows a steady cellular lattice, the complete reduced model sustains
the disordered, fluctuating state with transport that matches the DNS.

\subsection{Heat transport and flow speed}

\begin{figure}[t]
\centering
\subfloat[]{\includegraphics[width=0.48\textwidth]{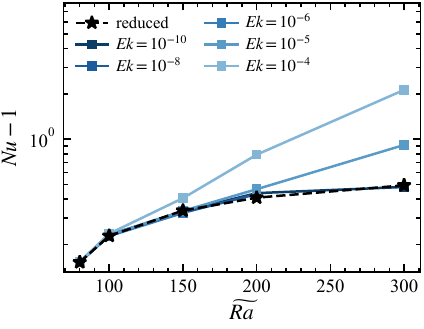}\label{fig:nu}}
\hfill
\subfloat[]{\includegraphics[width=0.48\textwidth]{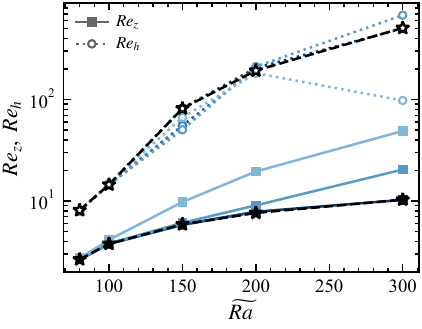}\label{fig:re}}
\caption{(a) Convective heat transport $\Nu-1$ and (b) vertical and horizontal Reynolds
numbers, $Re_z$ (filled symbols, solid lines) and $Re_h=(Re^{2}-Re_z^{2})^{1/2}$ (open symbols,
dotted lines), against the reduced Rayleigh number $\Rat$ for the reduced model and DNS.
Error bars are the standard error of each time average; most are smaller than the symbols.}
\label{fig:nu_re}
\end{figure}

The heat transport and flow speed, measured by $\Nu$, $Re_z$ and $Re_h$, are shown in figure~\ref{fig:nu_re} for all DNS and reduced model simulations. In general the magnetostrophic regime is characterized by weaker heat transport and slower vertical flow than the larger Ekman number DNS. We find that the DNS converge toward the magnetostrophic regime as the Ekman number is reduced: at $Ek=10^{-10}$ the DNS and the reduced model agree in $\Nu$ to within about $2\%$ at every $\Rat$, although at $\Rat=200$ the two smallest Ekman numbers agree more closely with each other than with the reduced model. As shown in \S\ref{S:regimes}, this agreement requires the depth-averaged vorticity equation \eqref{eq:barotropic_vort}; without it the reduced model gives $\Nu=1.94$ at $\Rat=100$, against $1.23$ with it and in the DNS. The two largest Ekman number DNS depart from the magnetostrophic regime as $\Rat$ is increased. At $Ek=10^{-4}$ the departure coincides with the transition to QG convection (\S\ref{S:regimes}); at $Ek=10^{-5}$ it occurs below the linear onset of the QG mode, $\Rat_c^{(\rm QG)}=394$, without a clear transition in the flow. In both cases the departure begins below the linear QG onset, and its exact cause is not yet understood, though the application of linear theory to these nonlinear states should be viewed with caution. The suppression of transport in the magnetostrophic regime is related to the presence of the depth-averaged flow (figure~\ref{fig:contrast} and \S\ref{S:lengths}), whose strength is measured by the horizontal Reynolds number $Re_h$ shown in figure~\ref{fig:nu_re}(b). The heat transport is nevertheless insensitive to the amplitude of this flow, which depends on the box width while $\Nu$ changes by about $1\%$ (\S\ref{S:numerics}). Whereas both Reynolds numbers increase monotonically for the reduced model, for $Ek=10^{-4}$ we observe a decrease in $Re_h$ at $\Rat=300$. The growth of the geostrophic flow is exhibited by the substantially larger values of $Re_h$ in comparison to $Re_z$ for the small-Ekman-number DNS and the reduced model; this behavior is one of the main reasons the simulations become increasingly demanding as $\Rat$ is increased. 

\begin{figure}[t]
\centering
\subfloat[]{\includegraphics[width=0.48\textwidth]{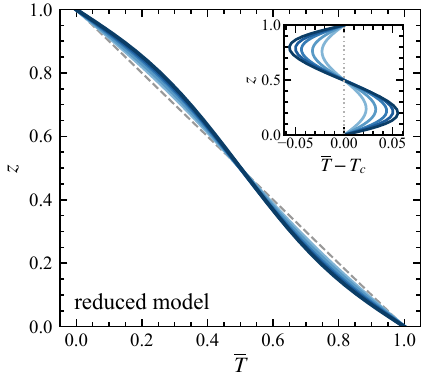}\label{fig:tmean}}
\hfill
\subfloat[]{\includegraphics[width=0.48\textwidth]{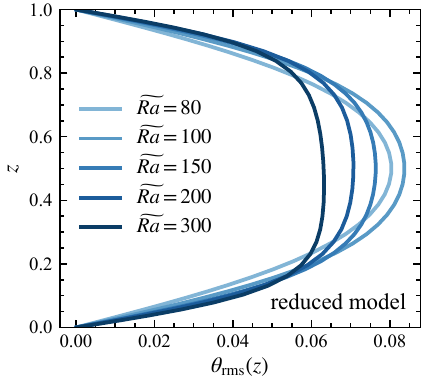}\label{fig:trms}}
\caption{(a) Mean and (b) rms temperature profiles of the reduced model. The dashed line is the
conduction profile $T_c=1-z$, and the inset of (a) shows the departure from conduction,
$\overline{T}-T_c$. }
\label{fig:profiles}
\end{figure}

Profiles of the mean temperature and rms temperature fluctuation are shown in figure~\ref{fig:profiles}. Consistent with the slow rise of the Nusselt number we find that the mean temperature remains close to the conductive state -- peak departures of just over $5\%$ from $T_c$ occur. The rms temperature fluctuation profiles show a low-order structure in the vertical and the peak value remains at the midplane, thus indicating that no thermal boundary layers have yet formed up to $\Rat =300$. This simplified structure is one of the reasons that a relatively small number of Chebyshev polynomials is needed to resolve the flows in the vertical (\S\ref{S:numerics}).

\subsection{Dissipation}
\begin{figure}[t]
\centering
\subfloat[]{\includegraphics[width=0.48\textwidth]{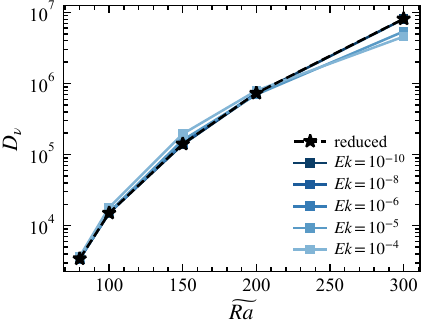}\label{fig:Dnu}}
\hfill
\subfloat[]{\includegraphics[width=0.48\textwidth]{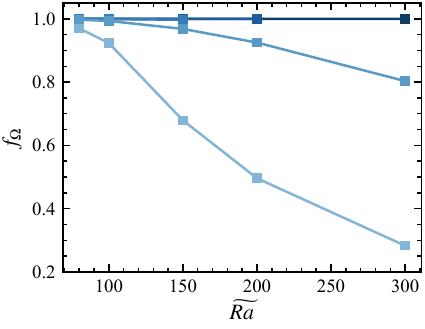}\label{fig:fnu}}
\caption{(a) Viscous dissipation rate $D_\nu=\langle|\wvec|^2\rangle_V$ against $\Rat$ for
all simulations. (b) Fraction of Ohmic dissipation,
$f_\Omega=D_\eta/(Ek\,D_\nu+D_\eta)$; reduced model has $f_\Omega=1$. Error bars are the
standard error of each time average; most are smaller than the symbols.}
\label{fig:dissipation}
\end{figure}

\begin{figure}[t]
\centering
\includegraphics[width=0.48\textwidth]{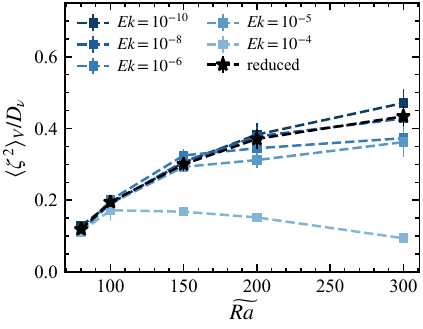}
\caption{Share of the viscous dissipation carried by the depth-averaged flow,
$\langle\zeta^2\rangle_V/D_\nu$, where $\zeta$ is the vertical
vorticity of the depth-averaged flow, versus $\Rat$ for $Ek=10^{-4}$ to $10^{-10}$
(color as in figure~\ref{fig:nu_re}; $3\lambda_c$ box) and for the reduced model
(stars). }
\label{fig:dnu_partition}
\end{figure}

The energy budget~\eqref{eq:budget} fixes the total dissipation, though the partition is controlled by the Ekman number and the associated degree to which the magnetostrophic balance is maintained.
Figure~\ref{fig:dissipation}(a) shows the viscous dissipation $D_\nu$ as a function of
$\Rat$: the curves for $Ek\le10^{-6}$ collapse, so $D_\nu$ approaches a finite,
nonzero limit as $Ek\to0$. The reduced model captures the viscous dissipation rate too, despite the fact that it does not allow for viscous dissipation to directly influence the heat transport. The viscous \emph{fraction} $f_\nu = Ek\,D_\nu/(Ek\,D_\nu+D_\eta) = 1-f_\Omega$ nonetheless tends to zero: because
$D_\nu$ and $D_\eta$ both remain finite, $f_\nu$ is proportional to $Ek$ and the balance becomes almost purely Ohmic: $f_\Omega\ge0.997$ at every value of $\Rat$ for
$Ek\le10^{-6}$ (figure~\ref{fig:dissipation}b). Only at the two largest Ekman numbers does
viscous dissipation take a significant share as $\Rat$ rises, $f_\Omega$ falling to $0.92$
at $Ek=10^{-5}$ and $0.50$ at $Ek=10^{-4}$ by $\Rat=200$. In terms of spatial variation, enstrophy, and hence viscous dissipation, peaks near the stress-free boundaries, whereas Ohmic dissipation is largest at the mid-plane (not shown); neither shows evidence of boundary-layer formation, consistent with the absence of thermal boundary layers discussed above. The share of $D_\nu$ carried by the depth-averaged flow, $\langle\zeta^2\rangle_V/D_\nu$, rises with $\Rat$ from $0.12$ to $0.43$ in the reduced model, and the DNS at $Ek\le10^{-8}$ follow the same curve (figure~\ref{fig:dnu_partition}); at $Ek=10^{-4}$ it instead falls above $\Rat=100$, to $0.09$ at $\Rat=300$. 

\subsection{Kinetic energy spectra and length scales}\label{S:lengths}

\begin{figure}[t]
\centering
\subfloat[]{\includegraphics[width=0.49\textwidth]{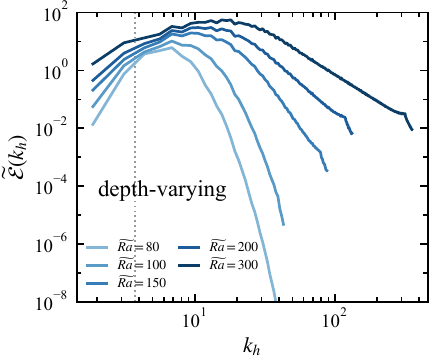}\label{fig:spec_bc}}
\hfill
\subfloat[]{\includegraphics[width=0.49\textwidth]{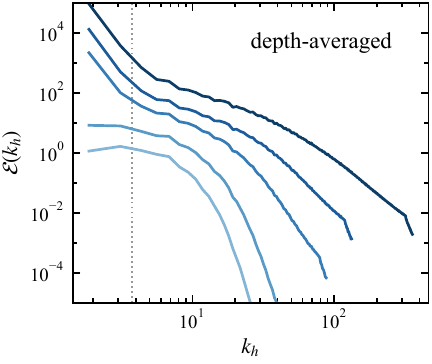}\label{fig:spec_bt}}
\caption{Time-averaged horizontal kinetic-energy spectra of the reduced model for $\Rat=80$ to $300$ (light to dark):
(a)~depth-varying, $\widetilde{\mathcal{E}}(k_h)$; (b)~depth-averaged, $\mathcal{E}(k_h)$. Each curve is time-averaged over the same window as the
$\Nu$ values of figure~\ref{fig:nu_re}. The dotted vertical line marks $k_c$, and each curve
ends at its own spectral cutoff.}
\label{fig:spectra_ke}
\end{figure}

Figure~\ref{fig:spectra_ke} shows the depth-averaged and depth-varying kinetic-energy spectra
$\mathcal{E}(k_h)$ and $\widetilde{\mathcal{E}}(k_h)$~\eqref{eq:ke_spectra} of each saturated
state. Each is time-averaged over the same window as the $\Nu$ values,
using the spectra written at every output time (at $\Rat=80$, from the saved states in the window).
The two behave quite differently. The depth-averaged spectrum peaks at the box scale for every
$\Rat\ge100$ and stays there: this is the condensate, and its share of the kinetic energy
rises from $0.23$ at $\Rat=80$ through $0.93$ at $\Rat=150$ to $0.99$ by $\Rat=300$, so
that at the largest $\Rat$ essentially all of the kinetic energy resides in a depth-invariant
flow at the largest available scale. The peak of the depth-varying spectrum, by contrast, shifts toward larger wavenumber
as $\Rat$ increases: the convection refines while the condensate does not move.

The depth-averaged spectrum also changes shape as $\Rat$ increases. Fitted over
$8\le k_h\le\min(60,k_{\max})$ its logarithmic slope rises monotonically from $\simeq-14$ at $\Rat=80$,
where viscosity cuts the spectrum off immediately beyond the peak and there is no
intervening range at all, through $\simeq-9$, $-4.8$ and $-2.9$ at $\Rat=100$, $150$ and $200$ to
$\simeq-2$ at $\Rat=300$. A range between the forcing and
dissipative scales is therefore opening as $\Rat$ increases, and it is this that makes the
resolution requirement grow so quickly. We do not attempt to assign it a cascade exponent.
The scale at which the depth-invariant mode is forced is not imposed but set by the convection
--- it follows the depth-varying peak, which migrates upward with $\Rat$ --- so the interval
available for a power law is both narrow and moving.

From the spectra we extract four horizontal length scales, all expressed as wavelengths.
Writing the spectral moments of a spectrum $E(k_h)$ as
\be
M_n = \int k_h^{\,n}\, E(k_h)\, dk_h ,
\ee
the spectral peak is simply
\be
k_p = \operatorname*{arg\,max}_{k_h} E(k_h) , \qquad \ell_p = 2\pi/k_p ,
\ee
and the integral scale is given by the
energy-weighted mean inverse wavenumber,
\be
\ell_{\rm int} = 2\pi\,\frac{M_{-1}}{M_0}
  = 2\pi\,\frac{\int k_h^{-1} E(k_h)\, dk_h}{\int E(k_h)\, dk_h} .
\label{eq:integral_scale}
\ee
We apply \eqref{eq:integral_scale} to the depth-averaged spectrum $\mathcal{E}(k_h)$ and
take $\ell_p(w)$ from the vertical-velocity spectrum $E_w(k_h)$.

These scales describe where the energy resides; a separate pair describes where it is
removed, and in the reduced system the two are set by different physics. Viscosity enters
only through the depth-averaged vorticity equation~\eqref{eq:barotropic_vort}, so the
dissipative cutoff of the flow is related to the enstrophy of the depth-averaged flow. Multiplying \eqref{eq:barotropic_vort} by $\zeta$
and averaging gives the enstrophy budget of the depth-averaged flow, whose viscous sink is the enstrophy dissipation rate
\be
\chi = \big\langle |\nabla_\perp\zeta|^{2}\big\rangle
  = \big\langle |\nabla\times(\zeta\zhat)|^{2}\big\rangle .
\label{eq:enstrophy_dissipation}
\ee
In a two-dimensional direct enstrophy cascade \cite{rK67,cL68,gB69,gB12} the dissipation scale
depends only on $\chi$, so dimensional
analysis yields the dissipation wavenumber
\be
k_\nu = \chi^{1/6} ,
\qquad \ell_\nu = 2\pi/k_\nu .
\label{eq:kraichnan_scale}
\ee
The fluctuating temperature is limited instead by thermal diffusion in
\eqref{eq:heat0}, and we characterize its cutoff by the thermal microscale
\be
\lambda_\theta = \left(\frac{\langle\theta^{2}\rangle}
                             {\langle|\nabla_\perp\theta|^{2}\rangle}\right)^{1/2} ,
\label{eq:thermal_scale}
\ee
plotted as the wavelength $2\pi\lambda_\theta$.

\begin{figure}[t]
\centering
\includegraphics[width=0.86\textwidth]{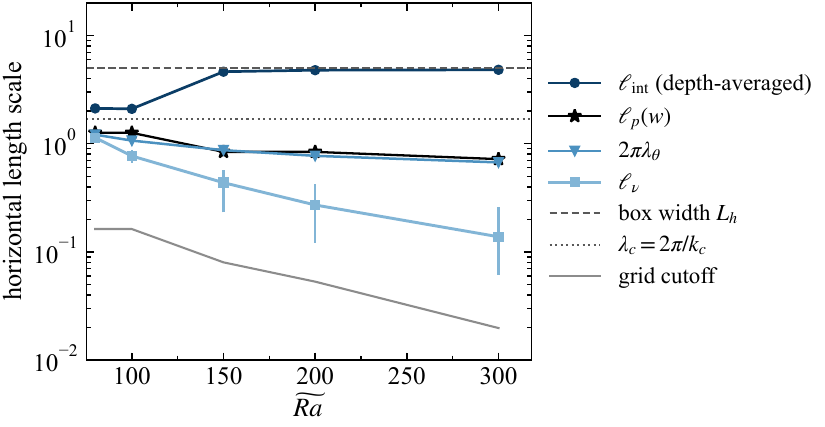}
\caption{Horizontal length scales of the reduced model against $\Rat$: integral scale
$\ell_{\rm int}$ of the depth-averaged flow~\eqref{eq:integral_scale}; peak $\ell_p(w)$ of
the vertical-velocity spectrum; thermal microscale $2\pi\lambda_\theta$~\eqref{eq:thermal_scale};
and enstrophy dissipation scale $\ell_\nu$~\eqref{eq:kraichnan_scale}. Dashed and dotted horizontal lines mark the box width and the critical wavelength,
and the grey line is the grid cutoff $2\pi/k_{\max}$ of each case.}
\label{fig:length_scales}
\end{figure}

Figure~\ref{fig:length_scales} shows the four scales for the reduced model. The energy-containing scales are flat or nearly so: the depth-averaged integral scale
saturates at the box width by $\Rat=150$ and stays there, and the peak wavenumber of the vertical-velocity
spectrum increases only from about $1.3k_c$ to $2.3k_c$ over the range of $\Rat$. The dissipative scales fall
monotonically over the same range, $\ell_\nu$ by a factor of eight, so that the separation
between the largest and smallest depth-averaged scales widens from a factor of two at
$\Rat=80$ to about thirty-five by $\Rat=300$. It is this
widening, and not the convective dynamics, that fixes the cost of the computation.

The thermal microscale tracks the convective scale: $2\pi\lambda_\theta$ lies within
$15\%$ of $\ell_p(w)$ at every $\Rat$. The depth-varying fields are smooth because thermal diffusion
acts on them directly --- the spectral tails of $\theta$ and $w$ remain four to six orders
below their peaks at grids where the tail of $\zeta$ does not --- and it is the shallow
depth-averaged spectrum that sets the grid.

The contrast between \eqref{eq:kraichnan_scale} and \eqref{eq:thermal_scale} is what
makes this system expensive to compute, and it differs from the situation in
rapidly rotating, non-magnetic convection. There the instability itself selects a small
scale, $k_c\sim Ek^{-1/3}$, far below the box scale.
Here the critical wavenumber of \eqref{eq:sigma_reduced} is of order unity and
independent of $Ek$: the convection is forced at large scale, the depth-invariant mode is
driven by the Reynolds stress of that large-scale flow, and its enstrophy is then carried
\emph{downscale} to a dissipative wavenumber. 

\subsection{Spectral transport}\label{S:transport}

\begin{figure}[tp]
\centering
\subfloat[]{\includegraphics[width=0.49\textwidth]{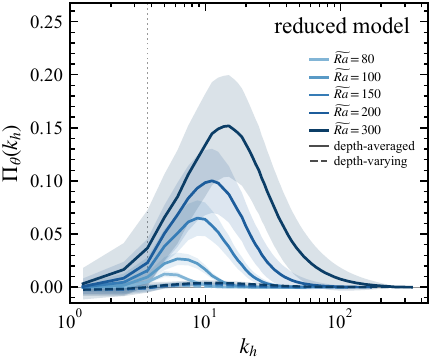}\label{fig:theta_flux_red}}
\hfill
\subfloat[]{\includegraphics[width=0.49\textwidth]{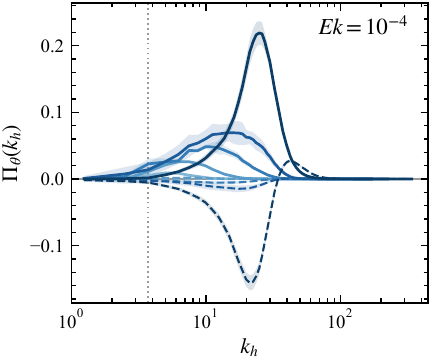}\label{fig:theta_flux_e4}}
\\
\subfloat[]{\includegraphics[width=0.49\textwidth]{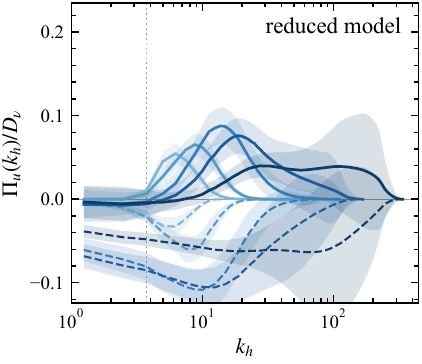}\label{fig:ke_flux_red}}
\hfill
\subfloat[]{\includegraphics[width=0.49\textwidth]{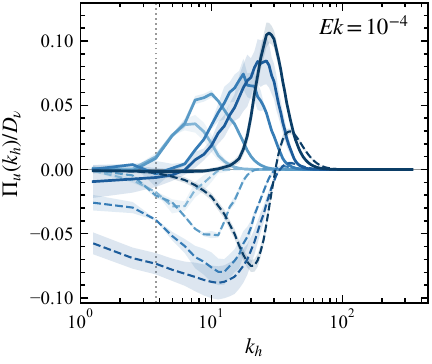}\label{fig:ke_flux_e4}}
\caption{Spectral fluxes for $\Rat=80$ to $300$ (light to dark):
(a,b) flux of temperature-fluctuation variance $\Pi_\theta[\mathbf{v}](k_h)$ of
\eqref{eq:theta_flux}; (c,d) flux of fluctuating kinetic energy $\Pi_u[\mathbf{v}](k_h)$ of
\eqref{eq:ke_flux}, divided by the time-averaged viscous dissipation $D_\nu$ of each case;
(a,c) reduced model, (b,d) DNS at $Ek=10^{-4}$. Solid lines: advection by the depth-averaged
flow $\uvec_\perp$; dashed lines: advection by the depth-varying flow $\widetilde{\uvec}$.
Shading is $\pm1$ standard deviation across the
snapshots. The dotted vertical line marks the critical wavenumber $k_c$.}
\label{fig:theta_flux}
\end{figure}

Figure~\ref{fig:theta_flux} shows the spectral fluxes~\eqref{eq:theta_flux}
and~\eqref{eq:ke_flux} carried by the depth-averaged and the depth-varying flow, for the
reduced model and for the DNS at $Ek=10^{-4}$. The DNS at $Ek=10^{-10}$ lies on the
reduced-model curves (not shown). In the reduced model the flux of
$\thp$ variance is carried almost entirely by the depth-averaged flow
(figure~\ref{fig:theta_flux_red}): $\Pi_\theta[\uvec_\perp]$ is positive at all $k_h$, and
its maximum increases monotonically with $\Rat$, from $0.012$ at $k_h\approx5$ for
$\Rat=80$ to $0.15$ at $k_h\approx15$ for $\Rat=300$, while
$\Pi_\theta[\widetilde{\uvec}]$ does not exceed $0.005$ at any $k_h$. The depth-averaged
flow therefore transfers temperature fluctuations from the scales at which they are
produced towards smaller scales, where they are diffused. At
$Ek=10^{-4}$ (figure~\ref{fig:theta_flux_e4}) the depth-averaged flux has the same sign and
a smaller magnitude for $\Rat\le200$ ($0.07$ at $\Rat=200$); at $\Rat=300$ both fluxes are
concentrated near $k_h\approx20$--$25$, with $\Pi_\theta[\uvec_\perp]$ reaching $0.22$ and
$\Pi_\theta[\widetilde{\uvec}]$ reaching $-0.16$, i.e.\ the depth-varying flow transfers
$\thp$ variance towards larger scales over $k_h\lesssim30$. The kinetic-energy fluxes
(figures~\ref{fig:ke_flux_red} and~\ref{fig:ke_flux_e4}) have opposite signs for the two
advecting flows in both cases: $\Pi_u[\widetilde{\uvec}]<0$ over nearly the whole range of
$k_h$, a transfer of kinetic energy towards larger scales by the depth-varying flow, and
$\Pi_u[\uvec_\perp]>0$ for $k_h\gtrsim k_c$, a transfer towards smaller scales by the
depth-averaged flow. With increasing $\Rat$ the peak of $\Pi_u[\uvec_\perp]$ moves to
larger $k_h$ in both. The reduced-model curves at $\Rat=300$ and $k_h\gtrsim100$ have a
spread across snapshots comparable to their mean (shading). In the reduced model the depth-varying flow carries no inertia, so of these diagnostics only $\Pi_\theta$ corresponds to a term in its dynamics; $\Pi_u$ is shown there for comparison with the DNS, in which it is a genuine transfer.

\FloatBarrier
\section{Conclusions}
\label{S:conclusions}

Planetary dynamos may be governed by a magnetostrophic force balance in which the Coriolis, Lorentz and buoyancy forces are of comparable magnitude. The difficulties associated with analyzing the dynamo problem in this regime are well known \cite{jT63}. Our goal with this work was to analyze a simplified magnetoconvection model in which a strong vertical field is imposed so that progress could be made more readily. Perturbation methods allow for a closed, asymptotically reduced model to be derived in the small Ekman number, magnetostrophic regime for this system. Direct numerical simulations exhibit convergence toward the asymptotic model as the Ekman number is reduced, thus providing verification of the model. The limit is singular: viscosity, which enters only the depth-averaged vorticity equation, is needed to determine that flow at every Ekman number, and omitting the flow changes the heat transport by order one, even though the viscous share of the energy budget vanishes as $Ek\to0$. The viscous dissipation rate itself approaches a finite value, which the reduced model reproduces. Over the range of Rayleigh numbers considered the mean temperature remains close to the conductive profile and no thermal boundary layers form. 

Whereas the linear magnetostrophic convection problem is inviscid, the nonlinear system relies on inertia and viscosity. Indeed, the depth-averaged flow becomes a two-dimensional turbulent state that is forced at relatively large scales (comparable to the depth of the layer), and its enstrophy is carried to much smaller scales, where it is dissipated by viscosity. This flow is fed by the Reynolds stresses of the depth-varying convection and comes to dominate the kinetic energy as the Rayleigh number increases; the heat transport depends on its presence but not on its amplitude. A spectral energy transport analysis shows that the depth-averaged flow continually shears the underlying convection and carries temperature variance to smaller scales. These features are what make this problem computationally demanding as the Rayleigh number is increased. 

Linear theory of the full problem shows that there are two competing modes in this system at small Ekman number -- the magnetostrophic mode at low wavenumber and low critical Rayleigh number and the QG mode at high wavenumber and larger critical Rayleigh number. The DNS reveal that the system can undergo a transition from magnetostrophic convection to QG convection provided the Rayleigh number is sufficiently large. This transition was observed for $Ek=10^{-4}$ and marked by the appearance of anisotropic, high wavenumber convection that is in sharp contrast to the large-scale flows in magnetostrophic convection. Further work is needed to better understand when QG convection sets in once the background system is nonlinear. This result likely applies to the work of Horn \& Aurnou~\cite{sH25}, who observed small-scale anisotropic convection in a regime that was thought to exhibit only magnetostrophic convection. This transition may be relevant for understanding dynamo simulations since the Rayleigh numbers employed are typically well beyond the onset of QG convection. Dynamo simulations that are characterized by leading order magnetostrophic balance show features that are consistent with the asymptotic behavior of QG convection~\cite{mC21,jN25}. 

These results bear on how laboratory experiments and DNS in this regime are interpreted. As in rapidly rotating convection, the depth-varying convection feeds a depth-invariant flow that accumulates at the box scale~\cite{kJ12,aR14,cG14,bF14,sM21,jN26}; the main difference lies in the forcing scale. In rapidly rotating convection the instability selects a small scale, $k_c\sim Ek^{-1/3}$, whereas here the magnetic field sets a convective scale comparable to the layer depth, so the depth-averaged flow is forced at large scale and much of the range of scales it occupies carries its enstrophy towards the viscous cutoff. Because viscosity controls the depth-averaged flow even as $Ek\to0$, and that flow in turn shears the convection and affects the heat transport, DNS that omit, enhance or otherwise alter viscosity, for example through hyperdiffusion or subgrid closures~\cite{jA17}, should be interpreted with care, since viscosity is the only process that removes energy from the depth-averaged flow; the Ekman number must also be small enough that the system remains below the onset of QG convection. In experiments, no-slip boundaries add Ekman--Hartmann friction that acts directly on the depth-averaged flow, as discussed below.

Extensions of the present work would be useful for broadening applications of this model to both laboratory experiments and dynamos. The stress-free boundary conditions were used for the sake of simplicity but Ekman--Hartmann layers will form in this system when no-slip conditions are applied. These boundary layers can both aid the analysis, by reducing the strength of the depth-averaged flow, and require substantially more numerical resolution in the vertical direction unless the effects of the boundary layers are parameterized through pumping conditions. The quasi-static approximation remains valid in laboratory experiments and makes the present analysis much simpler. In planetary cores the Maxwell stress terms neglected in \eqref{eq:barotropic_vort} will become important but will lead to additional complications as outlined by Taylor~\cite{jT63}.

\section*{Data accessibility}
The data are processed data: time averages, spectra, profiles and mid-plane
slices derived from the simulation output. The archive at \href{https://doi.org/10.5281/zenodo.24942071}{doi:10.5281/zenodo.24942071}~\cite{mC26data} contains
the numerical parameters of every simulation (grid, timestep, record and averaging window;
summarized in table~\ref{tab:numerics}), the time-averaged diagnostics, the input data of
every figure, and the scripts that produced the processed data and the figures, with a
read-me describing each file and column. The QuICC source is available at
\url{https://github.com/QuICC/}; the version and model files used will be archived with a DOI on acceptance.

\section*{Declaration of AI use}
The authors used Claude (Anthropic) for code development and to check text for errors (grammatical, factual, consistency).

\section*{Author contributions}
M.A.C.\ conceived and designed the study; M.A.C.\ and K.J.\ derived the
reduced model; M.A.C.\ and T.G.O.\ developed the numerical codes; M.A.C., R.C.\ and T.G.O.\
performed the simulations; M.A.C.\ and T.G.O.\ interpreted the results. M.A.C., R.C.\ and T.G.O.\
contributed to the manuscript, gave final approval for publication and agree to be held
accountable for the work performed therein.

\section*{Competing interests}
We declare we have no competing interests.

\section*{Funding}
This work was supported by the National Science Foundation through grant
EAR-1945270.

\section*{Acknowledgements}
This work is dedicated to the life and memory of Keith Julien who was a dear friend and devoted mentor. The Anvil supercomputer at Purdue University was made available through allocation
PHY180013 from the Advanced Cyberinfrastructure Coordination Ecosystem: Services \&
Support (ACCESS) program, which is supported by National Science Foundation grants
\#2138259, \#2138286, \#2138307, \#2137603 and \#2138296. Access to the Vista
supercomputer at the Texas Advanced Computing Center (TACC) was made available through
grant EAR24006.

\bibliographystyle{RS}
\bibliography{references}

\end{document}